\documentclass[aps,pra,10pt,notitlepage,nofootinbib,tightenlines,floatfix,
twocolumn,superscriptaddress]{revtex4-1}

\usepackage[margin=1in]{geometry}

\usepackage[colorlinks=true, allcolors=blue]{hyperref}
\hypersetup{
    colorlinks=true,      
    linkcolor=red,         
    citecolor=magenta,        
    filecolor=magenta,     
    urlcolor=cyan,          
    runcolor=cyan
}
\usepackage{bm,bbm,amssymb,amsmath,amsfonts,amsthm,mathrsfs,MnSymbol,times}
\usepackage{natbib}
\usepackage{graphicx}
\usepackage{amsmath}
\usepackage{mathtools}
\usepackage{multirow}
\usepackage{color}
\usepackage{bbold}
\usepackage[utf8]{inputenc}
\usepackage{empheq}
\usepackage{soul}
\usepackage[normalem]{ulem}
\usepackage{braket}
\usepackage{enumerate}
\usepackage[shortlabels]{enumitem}
\usepackage{blkarray}

\graphicspath{ {figures/} }

\begin{document}

\title{Graybox-Based Model Identification and Control of a Two-Qubit System}

\author{Abhiram Nallamalli}
\affiliation{Johns Hopkins Applied Physics Laboratory, Laurel, Maryland 20723, USA}
\affiliation{Whiting School of Engineering,
Johns Hopkins University, Baltimore, Maryland 21218, USA} 

\author{Shantanu Misra}
\affiliation{Whiting School of Engineering,
Johns Hopkins University, Baltimore, Maryland 21218, USA}

\author{Mayra Amezcua}
\affiliation{Johns Hopkins Applied Physics Laboratory, Laurel, Maryland 20723, USA}

\author{Gregory Quiroz}
\affiliation{Johns Hopkins Applied Physics Laboratory, Laurel, Maryland 20723, USA}
\affiliation{William H. Miller III Department of Physics \& Astronomy,
Johns Hopkins University, Baltimore, Maryland 21218, USA}

\begin{abstract}
Correlated noise is a significant source of error in contemporary quantum devices and remains a fundamental challenge for both characterization and control. In this work, we develop a graybox machine-learning approach for modeling and suppressing noisy dynamics in a two-qubit system. The method combines a physics-based whitebox description of controlled evolution with a neural-network blackbox that learns control-dependent noise operators directly from measurement data. Using datasets generated from dynamical decoupling sequences, the model is trained to predict expectation values for a tomographically complete set of two-qubit observables and initial states. We demonstrate that it accurately reconstructs key temporal and static noise features, including noise power spectra for spatiotemporally correlated noise, unwanted quantum crosstalk strengths, and coherent over-rotation errors due to gate imperfections. The resulting model is then employed as a surrogate for model-based quantum control, where it is coupled to a genetic algorithm to discover noise-tailored dynamical decoupling sequences. Filter-function analysis confirms that the optimized sequences reduce overlap with both temporal and static noise contributions. Together, these results demonstrate that graybox modeling provides an interpretable framework for two-qubit noise characterization and control, and suggest a path toward larger multi-qubit settings.
\end{abstract}

\maketitle

\section{Introduction}
Despite substantial advances in the design and control of quantum processors, contemporary quantum devices remain strongly limited by noise. These noise processes lead to computational errors and continue to restrict the performance of near-term hardware. In leading platforms, such as superconducting, semiconducting, and trapped-ion systems, noise has been shown to arise from both environmental and systematic sources and to exhibit nontrivial temporal and spatial correlations~\cite{bylander2011noise,sung2019non,von2020two,wudarskicharlf,wudarskinonergodic,maloneyqubitcontrol,oda2024sparsenonmarkoviannoisemodeling,paladino2002decoherance,lidar2020lecturenotestheoryopen,breuer2016colloquium,li2018concepts,Clerk2010qnma}. Such correlated noise can significantly impact the performance of error mitigation strategies~\cite{Schultz2022ZNE}, quantum error avoiding and correcting codes~\cite{NgPreskill2009Gaussian,PremakumarJoynt2018SpatialCorrelatedNoise,Ding2020FrequencyAwareCompilation,Quiroz2024DFS,Seif2024ContextAwareCompiling,Tripathi2022CrosstalkDD,Evert2024SyncopatedDD,Vezvaee2025HighFidelityLogicalQubits,Brown2025ChromaticSuppression}, and quantum algorithms~\cite{KattemolleBurkard2022,PellowJarman2023,Jamadagni2026PredictiveQAPerformance, Wang2025Surface} more broadly.

A key component of noise management is the construction of predictive noise models. Accurate models can be used to assess algorithmic noise susceptibility, guide error-mitigation strategies, and identify control schemes that balance performance with qubit and control-resource costs~\cite{oda2024sparsenonmarkoviannoisemodeling,larose2022mitiq,takagi2021optimal}. In many settings, noise modeling begins by specifying an analytic description of the underlying dynamics and fitting unknown parameters to characterization data. Common examples include quantum channel descriptions~\cite{lidar2020lecturenotestheoryopen}, quantum master equations~\cite{lidar2020lecturenotestheoryopen,campaioli2024quantummastertips,breuer2007openquantumsystems}, and stochastic Hamiltonian formalisms~\cite{crow2014sto,benedetti2015classicalnoisequbits,rossi2017shorttimeopensystems,halataei2017classicalquantumnoise,peng2022stochastichamiltonianformulation}. These approaches provide physically motivated and often interpretable descriptions, but their predictive power depends on how well the assumed model class captures the relevant noise processes present in the device.

This dependence on an assumed model class can become limiting when relevant noise mechanisms are unknown or difficult to model analytically. In such cases, a model may reproduce the characterization data used for fitting while still failing to predict experiments outside the training or calibration set~\cite{krastanov2020unboxing,fogarty2015nonexponential}. Machine-learning-based characterization provides one route to addressing this challenge by acting as flexible function approximators to learn aspects of noisy dynamics directly from data~\cite{aaronson2018online,ming2019quantum,youssry2019efficient,youssry2020modeling}. The subsequent model is used to design noise-suppressing optimized control schemes and improved algorithm error mitigation protocols~\cite{niu2019universal, bukov2018reinforcement, ostaszewski2019approximation, genois2021quantum, genois2024qmlsc}.

Among these approaches, physics-informed or graybox models are particularly attractive~\cite{Bohlin2006PracticalGreyBox}. Graybox models combine a whitebox component, which encodes known physical structure, with a blackbox component, which learns unknown or difficult-to-model dynamics from data. In quantum settings, this hybrid structure can improve interpretability, enforce physical constraints, and reduce the burden of specifying a complete analytical noise model. Recent work has demonstrated the promise of graybox approaches in both numerical and experimental settings, particularly for learning correlated noise processes~\cite{youssry2020pulsegraybox,youssry2024experimental,mayevsky2025quantumengineeringquditsinterpretable,youssry2020modeling, auza2024quantumcontrolpresencestrongly, youssry2026bayesianquantumsensingusing, pathumsoot2025probabilisticgrayboxcharacterizationquantum, Pathumsoot2026finiteshotgraybox}. 

Predictive graybox models are also promising tools for quantum optimal control~\cite{gordon2008optimal,biercuk2011dynamical}. Robust control design typically leverages either an analytically-derived noise model for open-loop learning or repeated access to an experimental device for closed-loop learning. The former inherits the limitations of inaccurate or incomplete modeling assumptions, while the latter can be computationally and experimentally expensive. Learned graybox surrogates offer an appealing alternative: once trained, they can be used within closed-loop optimization pipelines to search for noise-suppressing controls without repeatedly querying hardware~\cite{youssry2020modeling,auza2024quantumcontrolpresencestrongly}.

Despite these advantages, there remain several opportunities to extend graybox models for quantum noise characterization and control. Existing graybox studies have largely focused on learning effective non-Markovian noise dynamics for single-qubit systems and single-qudit control and pulse-design settings~\cite{youssry2020pulsegraybox,youssry2024experimental,mayevsky2025quantumengineeringquditsinterpretable}. Comparatively less attention has been given to the use of graybox models at the level of gate-based control protocols, where the relevant inputs are discrete control sequences rather than continuously parameterized pulses, thereby changing the associated control task from continuous pulse optimization to discrete sequence optimization. In addition, extending graybox noise-operator learning to realistic multi-qubit settings such as spatially and temporally correlated noise, inter-qubit crosstalk, and control errors remains an important open direction.

In this work, we address these directions by developing a graybox modeling framework for a two-qubit system evolving under spatiotemporally correlated noise and applying it to gate-based control sequences, specifically dynamical decoupling (DD) protocols~\cite{CarrPurcell1954,MeiboomGill1958,Hahn1950SpinEchoes,biercuk2011dynamical,pokharel2018fidelityimprovementdd,ezzell2023superconductingddsurvey,Tripathi2022CrosstalkDD,zhou2023crosstalkrobust,Evert2024SyncopatedDD,qiu2021coherenttwoqubitdd}. To adapt the graybox approach to this setting, we introduce an architecture that separately encodes the local control of each qubit, combines these representations through a shared recurrent layer designed to capture inter-qubit correlations, and predicts observable-dependent noise operators in a two-qubit Pauli basis. The resulting model learns effective control-dependent noise operators that enable prediction of observable expectation values across a tomographically complete set of observables and initial states. Using the trained model, we characterize both temporal and static noise features, including noise power polyspectral densities, parasitic $ZZ$ crosstalk, and coherent over-rotation errors due to gate imperfections. We then demonstrate the use of the graybox model as a surrogate for model-based control by performing genetic-algorithm (GA) optimization~\cite{Holland1975Adaptation, reeves2002genetic, mitchell1998introduction} of DD sequences. Together, these results show that graybox modeling can provide an interpretable and extensible framework for multi-qubit noise characterization and control in noisy quantum systems.

The structure of the manuscript is as follows. In Sec.~\ref{sec:background}, we introduce the two-qubit control and noise dynamical model used throughout the paper and present the graybox formulation that maps control sequences to effective noise operators. In Sec.~\ref{sec:modeltrainingvalidation}, we describe the simulated noise environments and the data-generation, training, and validation procedures. In Sec.~\ref{sec:modeltesting}, we then assess the trained models' ability to recover both temporally correlated noise spectra and static noise parameters. In Sec.~\ref{sec:grayboxdd}, we use the trained graybox models as surrogates for closed-loop optimization of DD sequences and analyze the spectral features of the resulting controls. We conclude with a summary of the main results and an outlook on extensions to larger multi-qubit systems and higher-level control protocols.

\section{Background}
\label{sec:background}

\subsection{Problem setting}
\label{sec:problemsetting}

We consider a two-qubit system governed by the Hamiltonian
\begin{equation}
    H(t) = H_C(t) + H_N(t),
    \label{eq:H-total}
\end{equation}
where \(H_C(t)\) denotes the applied control Hamiltonian and \(H_N(t)\) is the noise Hamiltonian. We model the control via
\begin{equation}
    H_C(t) = \sum_{j=1}^{2} \frac{\Omega_j(t)}{2}  X_j,
    \label{eq:Hc}
\end{equation}
where \(\Omega_j(t)\) is the time-dependent control amplitude applied to qubit \(j\), and \(X_j\) is the Pauli-\(X\) operator acting on that qubit. Below, we will focus on sequences of instantaneous $\pi$-pulses; thus, $\Omega_j(t)=\sum^{L_j}_{\ell=1}\pi\delta(t-t_{\ell,j})$. The pulse location for the $\ell$th pulse applied to the $j$th qubit is specified by $t_{\ell,j}$. From a gate-level perspective, this corresponds to sequences of $L_j$ gates consisting of \(I\) and \(X\).

In contrast to the control Hamiltonian, we leave the noise Hamiltonian unspecified. We assume that it can contain contributions arising from environmental fluctuations, imperfections in device fabrication, unwanted inter-qubit couplings, and imperfect calibration. All of these noise sources are assumed to be well-captured by an effective two-qubit Hamiltonian possessing deterministic and stochastic contributions. The latter---represented via classical stochastic processes coupled to the qubit system---can be a useful mean-field approach to modeling spatiotemporally correlated noise~\cite{crow2014sto, witzel2014sto, Schultz2021}. Such contributions will be a central source for noise considered in this work.

\subsection{Time-dependent Observable Dynamics}
Our goal is to characterize the response of a two-qubit observable \(O\) under noisy control over a total duration \(T\). Given an initial state \(\rho(0)\), the corresponding expectation value is
\begin{equation}
    \langle \overline{O(T)}\rangle = \mathrm{Tr}\!\left[\overline{U(T)\rho(0)U^\dagger(T)}O\right],
\end{equation}
where
\begin{equation}
    U(T)=\mathcal{T}\exp\!\left(-i\int_0^T H(s)\,ds\right)
\end{equation}
is the full time evolution operator and \(\mathcal{T}\) denotes the time ordering operator. Note that $\overline{\cdots}$ is the classical ensemble averaging that accounts for the stochastic contributions to $H_N(t)$.

Following Ref.~\cite{paz2017multiqubit}, we move to the toggling frame defined by the applied control. The control unitary is
\begin{equation}
    U_C(T)=\mathcal{T}\exp\!\left(-i\int_0^T H_C(s)\,ds\right),
\end{equation}
and the noise Hamiltonian in the toggling frame is
\begin{equation}
    \tilde{H}_N(t)=U_C(t)H_N(t)U_C^\dagger(t).
    \label{eq:Hn-rot}
\end{equation}
This induces a control-dependent noise unitary \(\tilde{U}_N(T)\), allowing the total propagator to be factored into the known control contribution and the control-modulated noise contribution: $U(T)=\tilde{U}_N(T) U_C(T)$.

With this decomposition, the expectation value can be rewritten as
\begin{equation}
\label{eq:main_graybox_theory}
    \langle \overline{O(T)}\rangle =
    \mathrm{Tr}\!\left[
    V_O(T)\,
    U_C(T)\rho(0)U_C^\dagger(T)\,
    O
    \right],
\end{equation}
where
\begin{equation}
    V_O(T)=\overline{ O^{-1}\tilde{U}_N^\dagger(T)\,O\,\tilde{U}_N(T)}.
    \label{eq:Vo}
\end{equation}
The operator \(V_O(T)\) captures the effect of the noise in the control frame and serves as the key quantity learned by the graybox model. In contrast, \(U_C(T)\rho(0)U_C^\dagger(T)\) represents the noiseless evolution under the applied control. This separation between known control dynamics and unknown noise dynamics forms the basis of the learning framework developed in this work and previous graybox studies~\cite{youssry2020pulsegraybox,  mayevsky2025quantumengineeringquditsinterpretable}.

\subsection{Methodology}

\subsubsection{Graybox models}

Learning the dynamics of the system implies learning the mapping from applied control to the noisy dynamics described by \(V_O(T)\). In the setting considered here, the system is subject to general unital noise processes with minimal prior assumptions, making general analytical characterizations of the control-to-\(V_O(T)\) map nontrivial without expensive tomography protocols. We therefore adopt a data-driven machine-learning approach with built-in physical structure, namely a graybox model.

Graybox models are physics-informed ML models that combine a whitebox component with a blackbox component. The whitebox encodes known physical relationships, while the blackbox uses learnable components such as neural networks to model unknown dynamics directly from data. This hybrid structure is especially useful in quantum settings, where purely blackbox models may lack interpretability and may fail to preserve physical constraints~\cite{Bohlin2006PracticalGreyBox}.

Equation~\eqref{eq:main_graybox_theory} naturally suggests a graybox decomposition~\cite{youssry2020modeling}. The blackbox takes the applied control as input and predicts \(V_O(T)\), while the whitebox combines the predicted \(V_O(T)\) with the known control evolution \(U_C(T)\), the initial state \(\rho(0)\), and the observable \(O\) to compute the corresponding expectation value \(\langle \overline{O(T)}\rangle\). Because the training target is the measured expectation value, the model can be trained directly from observable data obtained for multiple initial states and observables.

\subsubsection{Physical constraints}
The graybox structure already imposes a useful physical constraint by requiring the model outputs to enter the expectation-value expression in Eq.~\eqref{eq:main_graybox_theory}. For a two-qubit system, a general \(4\times4\) complex matrix requires 32 real parameters, corresponding to 16 real parts and 16 imaginary parts. However, the form of \(V_O(T)\) allows for a more compact parameterization.

Specifically, \(V_O(T)\) is constructed from the observable \(O\) and its noise-evolved version,
\begin{equation}
    \tilde{O}_N(T)=\tilde{U}_N^\dagger(T)\,O\,\tilde{U}_N(T),
\end{equation}
where \(\tilde{O}_N(T)\) is Hermitian. As such, \(\tilde{O}_N(T)\) can be expanded in the two-qubit Pauli basis $\mathcal{P}_2\in\{\sigma_\mu \otimes \sigma_\nu\}_{\mu,\nu=I,X,Y,Z}$. 

This implies that the relevant learned object can be parameterized by 16 real coefficients rather than 32 unconstrained real values per observable, which further reduces to 15 when removing the term proportional to identity on both qubits.

Prior graybox approaches have often used eigen-decomposition-based parameterizations~\cite{mayevsky2025quantumengineeringquditsinterpretable,youssry2020modeling}. For a \(d\)-level system, such a parameterization requires \(3d(d-1)/2+2d\) real parameters. In the present two-qubit case (\(d=4\)), this yields 26 parameters. By contrast, the Pauli-basis parameterization used here scales as $d^2$, requiring fewer parameters for all $d$ and provides a more direct physical interpretation, since the learned coefficients quantify the action of the noise in a basis of experimentally relevant observables.

\subsubsection{Graybox model architecture}
The graybox architecture is designed to predict expectation values for a tomographically complete set of observables and initial states within a single model. To achieve tomographic completeness, the observables must form a complete orthonormal operator basis on the two-qubit Hilbert space. Hence, we again use $\mathcal{P}_2$, which

yields 15 nontrivial two-qubit observables. For the initial states \(\rho(0)\), we use the 36 poles of the two-qubit Bloch sphere, which are $\ket{i} \otimes \ket{j}$ for  $i,j\in\{x+, x-, y+,y-,z+,z-\}$. 

\begin{figure*}[ht]
    \centering
    \includegraphics[width=\textwidth]{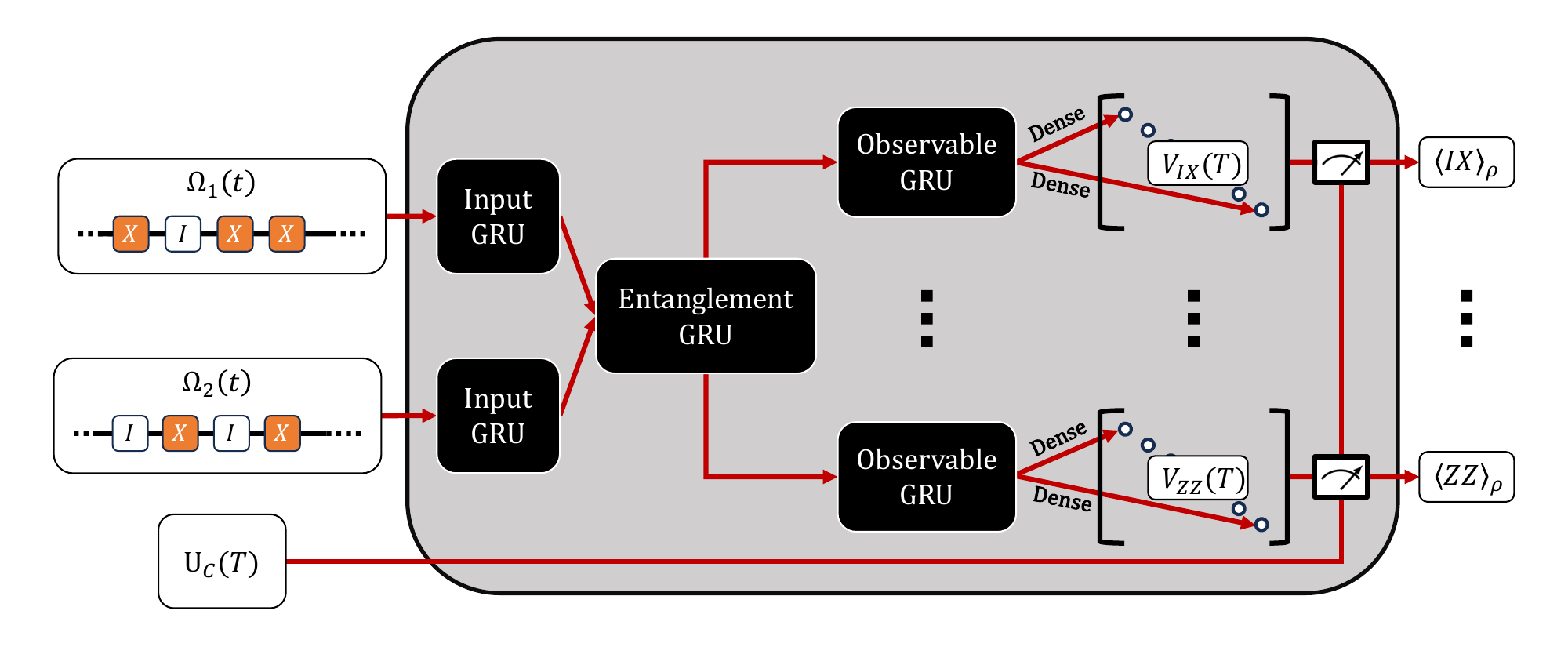}
    \caption{Schematic of the two-qubit graybox architecture. The control sequences applied to each qubit are first processed by separate input GRUs to encode local temporal features. Their outputs are combined through an entanglement GRU designed to capture inter-qubit correlations. The resulting shared representation is passed to observable-specific GRUs, one for each nontrivial two-qubit Pauli observable, followed by 16-node dense layers that output the coefficients defining \(V_O(T)\). These learned operators are then passed to the whitebox component, which combines them with the known control evolution and the chosen initial state to compute the corresponding observable expectation values.}
    \label{fig:mlgraph}
\end{figure*}

The model takes the control sequences \(\Omega_1(t)\) and \(\Omega_2(t)\) as inputs and predicts the expectation values associated with the selected observables. The blackbox component maps the control inputs to \(V_O(T;\{\Omega_j(t)\})\), while the whitebox component uses the predicted noise operators together with \(U_C(T)\) to compute the observable expectation values according to Eq.~\eqref{eq:main_graybox_theory}. The overall structure is illustrated in Fig.~\ref{fig:mlgraph}.

The blackbox component is implemented using gated recurrent units (GRUs) together with dense output layers. GRUs are a type of recurrent neural network well suited to learning temporal dependencies, making them a natural choice for sequence-based control inputs ~\cite{cho2014propertiesneuralmachinetranslation}. The dense layers serve as output heads that map the learned temporal features to the coefficients parameterizing \(V_O(T)\).

The architecture begins with two parallel input GRUs, one for each qubit, to encode local temporal features of the applied controls. Their outputs are then combined through an entanglement GRU, which is designed to capture shared features associated with inter-qubit noise correlations. The output of the entanglement GRU is then passed to 15 observable-specific GRUs, each corresponding to one element of the two-qubit Pauli basis. These branches produce observable-dependent latent representations that are mapped by 16-node dense layers to the coefficients defining \(V_O(T;\{\Omega_j(t)\})\).

The whitebox component implements the known quantum evolution. It converts the applied control Hamiltonian into the corresponding unitary \(U_C(T)\) and combines this with the predicted noise operators \(V_O(T;\{\Omega_j(t)\})\), the chosen initial state \(\rho(0)\), and the observable \(O\) to compute the predicted expectation values.

The architecture can be extended beyond two-qubit systems by adding one input GRU for each qubit and using a shared entanglement GRU to learn correlations between all the qubits. The observable-specific branches and the size of the learned operators would then be determined by the chosen $n$-qubit operator basis. In the Pauli-basis construction used here, this would correspond to $4^n-1$ nontrivial observable branches and $4^n$ real coefficients per learned operator.

\subsubsection{Noise-optimized control}
\label{subsubsec:noise-opt-ctrl}
The learned operator \(V_O(T)\) also provides a natural objective for model-based optimal control. If \(V_O(T)=I\), then the noise contribution vanishes in Eq.~\eqref{eq:main_graybox_theory}, leaving only the noiseless controlled evolution. Although exact cancellation may not be achievable in practice, one can search for control sequences that drive \(V_O(T)\) as close as possible to the identity.

Because \(V_O(T)\) depends on the applied control and is inferred by the blackbox model, the trained graybox architecture can be used as a surrogate within a closed-loop optimization routine. In general, the optimal control is defined by
\begin{equation}
\label{eq:cost_equation}
    \Omega_j^*(t)=
    \arg\min_{\Omega_j(t)}
    C\!\left(V_O(T;\Omega_j(t)), I\right),
\end{equation}
where \(C\) is a cost function that measures the distance between the learned noise operator and the identity. In later sections, we use this formulation to identify candidate DD sequences that suppress the learned noise dynamics.

\section{Model Training and Validation}
\label{sec:modeltrainingvalidation}

In this section, we evaluate the graybox model on simulated two-qubit noise environments designed to capture representative combinations of spatiotemporally correlated environmental noise, coherent control errors, and unwanted qubit-qubit interactions. Because the training data are generated numerically, the underlying noise model is known and can be used as a reference for validation. In an experimental setting, these noise parameters would not be known \emph{a priori}; instead, one would obtain measurement data from the device and use the graybox model to infer the effective noise dynamics directly from the observations.

We first describe the simulated noise scenarios and data-generation procedure. We then summarize the model-training pipeline and assess the trained model through spectroscopy-based recovery of temporal noise spectra and fit-based extraction of static noise parameters.

\subsection{Sequence Construction}
We train the graybox model using randomly generated control sequences consisting of $I$ and $X$ gates on each qubit. The input feature vectors are composed of binary elements denoting the presence or absence of an $X$ gate. This representation is inspired by the dynamics generated by Eq.~\eqref{eq:H-total}, which can be expressed as
\begin{equation}
    P_K f_{K} P_{K-1} f_{K-1} \cdots P_1 f_1,
    \label{eq:seq}
\end{equation}
where the gate $P_j\in\{I, X_1, X_2, X_1 X_2\}$ and $f_j=\mathcal{T}\exp\left(-i \int^{t_j}_{t_{j-1}} H_N(t) dt\right)$. Here, we will assume that the inter-pulse delays---where the system is allowed to freely evolve according to the dynamics generated by $H_N(t)$---are fixed such that $t_j = j \tau$.
In this regime, it is convenient to represent Eq.~\eqref{eq:seq} via $\mathcal{S}_\ell = [s^{(\ell)}_1, s^{(\ell)}_2, \cdots, s^{(\ell)}_K]$ for qubit $\ell$. The elements $s^{(\ell)}_j=0,1$ if an identity or $X_\ell$ gate is applied, respectively,  at location $j$. The sequences are constrained such that the net control evolution on each qubit satisfies 
\begin{equation}
U_{C,j}(T)=I
\label{eq:dd-cond}
\end{equation}
As a result, only $\mathcal{S}_\ell$ with an even number of ones is permitted. This particular sequence construction and total evolution condition follows DD protocols commonly utilized to suppress spatial and temporally correlated noise~\cite{PazSilva2016,oda2024sparsenonmarkoviannoisemodeling} and amplify noise in characterization settings~\cite{Alvarez2011,Szankowski2017,Krzywda2019,amezcua2026assessingspatiotemporallycorrelatednoise}.

\subsection{Noise Model Scenarios}
\label{noisemodelscenarios}
We evaluate the graybox technique under a two-qubit noise Hamiltonian with contributions from environmental dephasing, unwanted qubit-qubit interactions, and imperfect control. We partition the noise Hamiltonian as
\begin{equation}
    H_N(t) = H_{E+J}(t) + H_{N,C}(t),
    \label{eq:Hn}
\end{equation}
where \(H_{E+J}(t)\) contains control-independent noise sources and \(H_{N,C}(t)\) models control noise. More concretely, 
\begin{equation}
    H_{E+J}(t) = \beta_1(t) Z_1 + \beta_2(t) Z_2 + J Z_1 Z_2,
\end{equation}
with the first two terms describing time-dependent (environmentally-induced) dephasing noise on each qubit. The coefficient \(\beta_j(t)\) is a zero-mean Gaussian stochastic process with two-point correlation function
\begin{equation}
    C_{jk}(t) = \overline{ \beta_j(t)\beta_k(0) }.
\end{equation}
The autocorrelations (\(j=k\)) characterize temporally correlated dephasing on each qubit, while the cross-correlations (\(j\neq k\)) capture spatial correlations between the two noise environments. The associated power spectral densities are given by
\begin{equation}
    S_{jk}(\omega) = \mathcal{F}\!\left[C_{jk}(t)\right],
\end{equation}
where \(\mathcal{F}\) denotes the Fourier transform.

To model coherent control imperfections, we include
\begin{equation}
    H_{N,C}(t) = \sum_{j=1}^{2}  \epsilon_j\frac{\Omega_j(t)}{2}  X_j,
\end{equation}
where \(\epsilon_j<1\) denotes a multiplicative amplitude error on qubit \(j\). Although amplitude errors may in general be time dependent~\cite{Kabytayev2014,Milne2020}, they are often slowly varying on the timescales relevant to the control sequences~\cite{Low2014,Su2021, paz2017multiqubit}. We therefore model them as constant over-rotation terms in this work.

By selectively enabling or disabling components of \(H_N(t)\), we define three representative noise scenarios: (A) spatiotemporally correlated dephasing with \(ZZ\) crosstalk, (B) temporally correlated dephasing with \(ZZ\) crosstalk and coherent over-rotation errors, and (C) spatiotemporally correlated dephasing with a high-frequency feature. We describe each in detail below.

\textbf{Scenario (A):} Here, the model is evaluated against stochastic noise and static qubit-qubit coupling. This scenario provides a physically relevant test case for multi-qubit noise characterization in systems such as superconducting qubits, where spatial and temporally correlated dephasing and residual $ZZ$ coupling are prevalent error mechanisms~\cite{fors2024comprehensiveexplanationzzcoupling, zhou2023crosstalkrobust, von2020two,amezcua2026assessingspatiotemporallycorrelatednoise}.
The noise Hamiltonian is taken to be $H_N(t)=H_{E+J}(t)$, where the noise PSDs are set by $S_0(\omega)=A/\omega^{0.5}$ with $A$ chosen such that the total power $P_0=5\times 10^{-3}\,\mathrm{Hz}^2$. The self-spectra are selected to be $S_{1,1}(\omega)= S_0(\omega)$ and $S_{2,2}=0.5 S_0(\omega)$, while the cross-spectra is $S_{1,2}=0.7 S_0(\omega)$. The $ZZ$ interaction strength is set to $J=0.005\pi/\tau$.

\textbf{Scenario (B):} In this dataset, we include coherent control errors and relax complexity on our dephasing noise. This scenario is designed to test whether the graybox model can distinguish stochastic dephasing, static $ZZ$ coupling, and coherent control imperfections when they are present simultaneously. This is a useful case because coherent over-rotation errors from imperfect calibrations and unwanted two-qubit couplings from inherent device design can produce structured, non-stochastic signatures in measured observables that are not captured by dephasing spectra alone.
The noise Hamiltonian is Eq.~\eqref{eq:Hn} where $A$ chosen so the total power $P_0=3\times 10^{-3}\,\mathrm{Hz}^2$ with $S_{1,1}(\omega)=S_0(\omega)$, $S_{2,2}(\omega)=0.5 S_0(\omega)$, $J=0.0025\pi/\tau$, and coherent error strengths $\epsilon_1=0.01$ and $\epsilon_2=0.005$.

\textbf{Scenario (C):} Here we focus on spatiotemporally correlated dephasing alone (i.e., $H_N(t)=H_{E+J}(t)$ with $J=0$), where a resonance peak is included in the base PSD. This scenario is designed to test whether the graybox model can recover localized spectral features in addition to broadband temporal correlations and spatial cross-correlations. It is therefore a more stringent spectroscopy test than scenarios (A) and (B), since narrow spectral features can be missed or smoothed out if the learned model does not accurately capture the frequency-dependent noise response. This scenario is specified by $S_0(\omega)=A/\omega^{0.5} + S_r(\omega)$, where 
\begin{equation}
    S_r(\omega) =3.8A\exp\left[\frac{(\omega-0.65)^2}{2(0.13)^2}\right]+4.5A\frac{\omega^5}{\omega^5+(0.72)^5}.
\end{equation}
The first part corresponds to a resonance peak while the second part corresponds to a high-pass contribution in the PSD. $A$ is chosen such that the total power $P_0=2\times 10^{-3}\,\mathrm{Hz}^2$. The self-spectra for each qubit and cross-spectra are specified by $S_{1,1}=2S_0(\omega)$, $S_{2,2}(\omega)=0.7 S_0(\omega)$, and $S_{1,2}=0.95 S_0(\omega)$, respectively.

\subsection{Data Generation}
\label{data_gen}

We consider sequence lengths of $K=32, 32, 16$ gates for scenarios (A), (B), and (C), respectively. For each noise scenario, we generate 3125 random sequences. For every sequence, the two-qubit system is initialized in each of the selected input states and evolved using numerical Monte Carlo simulations leveraging Schr{\"o}dinger Wave Autoregressive Moving Average (SchWARMA) models to generate the spatiotemporally correlated noise processes~\cite{Schultz2021, Murphy2022}. Noise-averaged expectation values are then computed for all observables used in training. Unless otherwise stated, the averages are taken over 1000 noise realizations.

Independently for each qubit, for a sequence of length \(K\), the control is generated as follows:
\begin{enumerate}
    \item We sample a Gaussian random variable with mean \(K/4\) and standard deviation \(\sqrt{K}/1.5\), and double the sampled value to obtain \(K_X\), the number of \(X\) gates in the sequence. This construction ensures that \(K_X\) is even, consistent with the constraint in Eq.~\eqref{eq:dd-cond}.
    \item The \(K_X\) gates are then placed uniformly at random throughout a sequence of length \(K\), with the remaining positions filled by identity operations.
\end{enumerate}

This sampling strategy provides broad coverage over control sequences with different pulse densities while preserving the fixed-endpoint control constraint. We find this approach to be particularly important for capturing sequences with a varying number of $X$ gates. Using a simple binomial sampling approach, where each gate is either $I$ or $X$, yields a sharp bias towards sequences with $K/2$ $X$ gates. Gaussian sampling alleviates this by broadening the tails of the distribution, which is more favorable for ensuring the model sufficiently learns a diverse set of control sequences during training. More details regarding this sampling method are described Appendix~\ref{app:data_gen_app}.

\subsection{Graybox Model Training}

Each graybox model is implemented in TensorFlow/Keras~\cite{tensorflow2015whitepaper} and trained separately for the three noise scenarios. For each scenario, 2500 sequences are used for training and 625 for validation. We find that utilizing less sequences for the training set degrades model performance, while using more sequences overall doesn't improve model performance. The model parameters are optimized for 500 epochs by minimizing the mean squared error (MSE) 
\begin{equation}
    D_{\mathrm{MSE}}=\frac{1}{N_O}\sum_{O\in \mathcal{P}_2/I} \left[\braket{\overline{O(T)}}_{\mathrm{sim}} - \braket{\overline{O(T)}}_{\mathrm{pred}}\right]^2
\end{equation}
where $\braket{\overline{O(T)}}_{\mathrm{sim}}$ and $\braket{\overline{O(T)}}_{\mathrm{pred}}$ denote the simulated and predicted expectation values, respectively. The MSE is taken over the set of two-qubit Pauli operators $\mathcal{P}_2$, less the identity, resulting in a set of size \(N_O=15\).

The validation set is used only for performance monitoring and model selection; it does not contribute to parameter updates. After training, we retain the model checkpoint with the lowest validation MSE. Training curves for all three scenarios are provided in Appendix~\ref{app:model_training}.

Across all scenarios, the training and validation losses both decrease to approximately \(10^{-5}\), indicating stable convergence. More importantly, as shown in the next section, the trained models generalize sufficiently well to accurately recover temporal and static noise parameters from previously unseen control protocols.

\section{ Model Testing}
\label{sec:modeltesting}
\subsection{Temporally Correlated Noise Characterization}
To evaluate whether the trained graybox model captures the noisy dynamics generated by Eq.~\eqref{eq:H-total}, we apply quantum noise spectroscopy (QNS)~\cite{bylander2011noise,Alvarez2011,Szankowski2017,paz2017multiqubit,von2020two,maloneyqubitcontrol,amezcua2026assessingspatiotemporallycorrelatednoise} to the model outputs and compare the resulting estimates with both the ground-truth noise parameters used to generate the training/testing data and the corresponding quantities extracted directly from numerical simulation. Throughout this subsection, ``theoretical'' refers to the spectra or static parameters defining the noise model, ``simulated'' refers to estimates obtained by numerically simulating the characterization protocol, and ``predicted'' refers to estimates obtained by applying the same protocol to the trained graybox model.

\subsubsection{Two-Qubit Quantum Noise Spectroscopy}
QNS uses controlled qubit evolution to probe environmental noise in the frequency domain. In this framework, control sequences are employed to modify the system's frequency response, commonly referred to as the filter function. The spectral overlap between a filter function and noise PSD dictate the noise-induced decay rate of survival probabilities and expectation values. QNS leverages this relationship as a characterization tool, in which carefully crafted control sequences are employed to systematically probe the spectral features of the noise. Characterization is typically accomplished by representing the spectral overlap integral as a discrete sum and casting the estimation of $S_{ij}(\omega)$ as a linear inversion problem. We further elaborate on spectrum estimation via QNS in Appendix~\ref{app:qns_prot}.

Here, we employ fixed-total-time pulse sequences (FTTPS)~\cite{Schultz2021,Murphy2022} to perform QNS. FTTPS are attractive because they solely consist of single-qubit gates, even in the multi-qubit setting~\cite{zhou2023crosstalkrobust, amezcua2026assessingspatiotemporallycorrelatednoise}. For this reason, they are highly attractive for experimental settings, and have been used in both in-house experimental systems~\cite{Murphy2022, amezcua2026assessingspatiotemporallycorrelatednoise} and cloud-based platforms~\cite{Murphy2022, zhou2023crosstalkrobust}. In addition, FTTPS afford a localized frequency response that enables better conditioned reconstruction matrices than previously utilized sequences~\cite{paz2017multiqubit, amezcua2026assessingspatiotemporallycorrelatednoise}.

In the two-qubit case, the FTTPS protocol consists of two sequence classes: cosine and sine FTTPS. Cosine FTTPS includes $M/2$ distinct sequences, with each sequence consisting of $M$ gates. The $m$th FTTPS is composed of $I$ and $X$ gates, where $X$ gates are located at the zero crossings of $\cos(\pi (m-1)k/M)$, $k,m=1,2,\ldots, M/2$ rounded to the nearest integer. Sine FTTPS is similarly constructed, with $X$ gates located at the zero crossings of $\sin(\pi (m-1)k/M)$. The lowest order cosine and sine FTTPS are essentially the well known Carr-Purcell-Meiboom-Gill (CPMG)~\cite{CarrPurcell1954, MeiboomGill1958} and spin echo~\cite{Hahn1950SpinEchoes} sequences, respectively. The protocol is implemented by initializing the qubits in either $\ket{+x}$ or $\ket{+z}$, executing various combinations of the cosine and sine variants, and measuring along $X$ or $Y$. We provide further details on the protocol in Appendix~\ref{app:qns_prot}.

\subsubsection{Characterizing Model Outputs via QNS}
\begin{figure*}[ht]
    \centering
    \begin{tabular}{cc} 
        \includegraphics[width=1\textwidth]{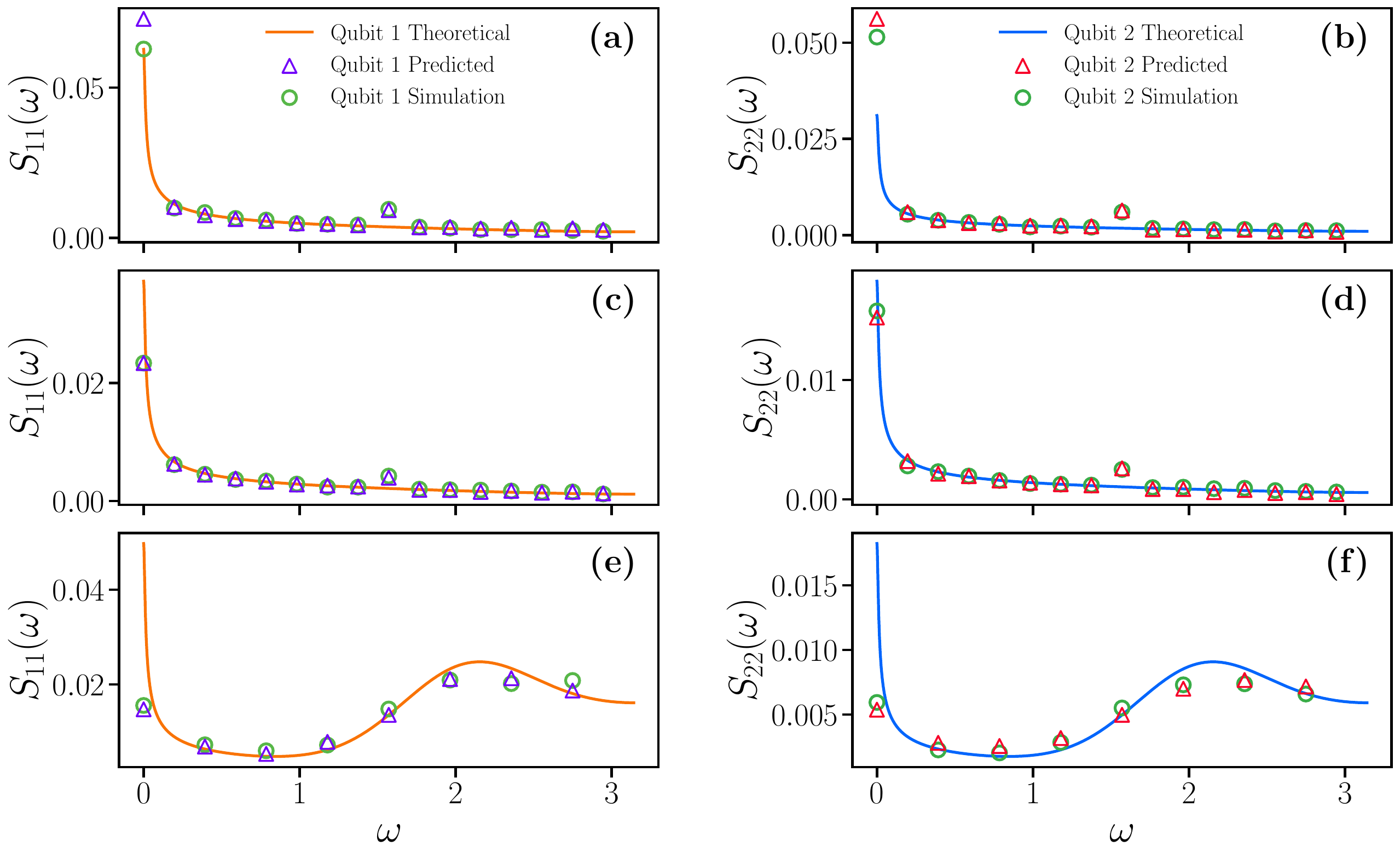}
    \end{tabular}
    \caption{Self-spectra reconstructions for noise scenarios (A)--(C). The top row corresponds to scenario (A), while the middle and bottom show results for (B) and (C). For each scenario, the left column shows the reconstructed self-spectrum \(S_{1,1}(\omega)\) for qubit 1 and the right column shows \(S_{2,2}(\omega)\) for qubit 2. ``Theoretical'' denotes the spectrum used to generate the simulated noise, ``simulated'' is the estimate obtained directly from the numerical QNS protocol, and ``predicted'' signifies the estimate obtained from the trained graybox model under the same protocol. The graybox predictions closely track both the simulated and theoretical spectra across all three scenarios.}
    \label{fig:qns-graphs-individual}
\end{figure*}

We apply FTTPS to the trained graybox model and compare the resulting predicted spectra to the theoretical spectra and the spectra recovered directly from numerical simulation. Figure~\ref{fig:qns-graphs-individual} shows the reconstructed self-spectra \(S_{1,1}(\omega)\) and \(S_{2,2}(\omega)\) for the three different noise model scenarios discussed in Sec.~\ref{noisemodelscenarios}. The simulated FTTPS reconstructions are produced using 1000 noise realizations.

The reconstruction accuracy is assessed via the mean absolute percentage error (MAPE):
\begin{equation}
    \mathrm{MAPE}
    =
    \frac{2}{M}
    \sum_{i=1}^{M/2}
    \left|
    \frac{S_{\mathrm{sim}}(\omega_i) - S_{\mathrm{pred}}(\omega_i)}
         {S_{\mathrm{sim}}(\omega_i)}
    \right| \times 100\%.
\end{equation}
where $S_{\mathrm{sim}}(\omega_i)$ and $S_{\mathrm{pred}}(\omega_i)$ represent the simulated and predicted spectra.

Self-spectra reconstructions for noise scenario (A) are shown in Fig.~\ref{fig:qns-graphs-individual}(a)-(b). We find good agreement between the theoretical, simulated, and model-predicted. For qubit 1 and 2, we find MAPEs of \(10.1\%\) and \(11.2\%\), respectively. We observe the most significant deviations from the theoretical spectra at the first point and middle point, corresponding to sequences $0$ and $K/4$, respectively. The first point corresponds to a Ramsey sequence with all $I$ gates. This discrepancy arises from increased prediction error in the gray-box model under higher-noise conditions. Overall, we observe that the discrepancy grows as the total noise power increases. The deviation at the midpoint is artificial, arising from limited frequency resolution in the FTTPS filter functions; however, it can be overcome by considering larger $K$ values~\cite{Murphy2022}.

Similarly, we show the results for noise scenarios (B) and (C) in Fig.~\ref{fig:qns-graphs-individual}(c)-(d) and (e)-(f). Good agreement is observed between the simulated and model-predicted reconstructions. For noise scenario (B), we observe the same deviations from the theoretical spectra as for noise scenario (A). Notably, for noise scenario (C), we observe the most significant deviation from the theoretical PSDs in the proximity of the high-frequency feature. The model performs equivalently to the simulated in this region, which indicates that the deviations are not due to inaccurate learning, but rather limited frequency resolution. For qubit 1 and 2, we find MAPEs of \(5.1\%\) and \(11.2\%\), respectively, for noise scenario (B), and \(7.0\%\) and \(12.4\%\) for noise scenario (C).

\begin{figure*}[t]
    \centering
    \begin{tabular}{cc} 
        \includegraphics[width=1\textwidth]{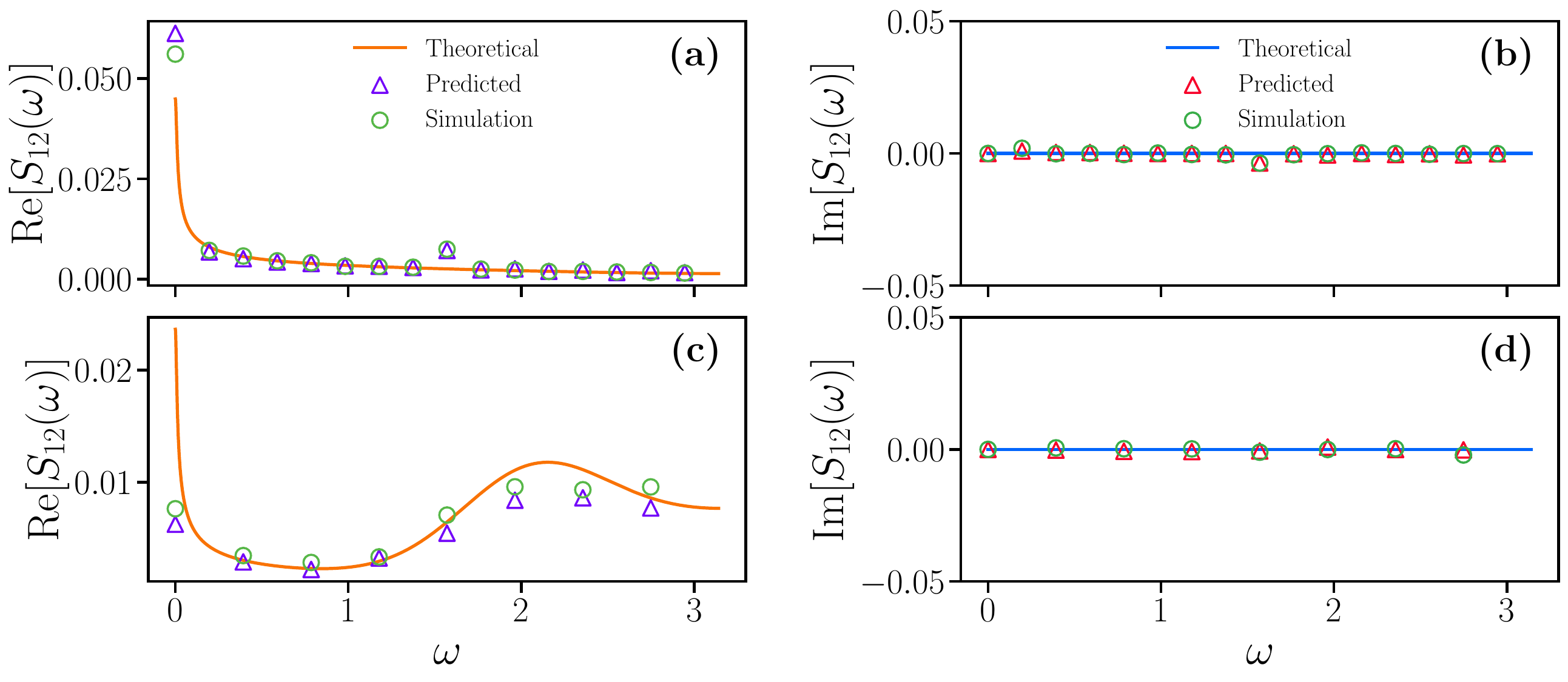}
    \end{tabular}
    \caption{QNS cross-spectral reconstructions for noise scenarios (A) and (C); the two cases with spatially correlated dephasing. Scenario (A) is shown in the top row, while the bottom row displays the results for scenario (C). The left and right columns show the real and imaginary components of the cross-spectrum $S_{1,2}(\omega)$. The graybox model reproduces the spectra observed in the numerical simulations and remains in good agreement with the underlying theoretical spectra.}
    \label{fig:qns-graphs-crosscorr}
\end{figure*}

Reconstructions for noise scenarios with cross-spectra [(A) and (C)] are shown in Fig.~\ref{fig:qns-graphs-crosscorr}. Here, \(\mathrm{Re}[S_{1,2}(\omega)]\) and \(\mathrm{Im}[S_{1,2}(\omega)]\) denote the real and imaginary components of the cross spectrum between \(\beta_1(t)\) and \(\beta_2(t)\). The predicted cross spectra again show good agreement with the simulated and theoretical results, indicating that the graybox model captures not only local temporal structure but also spatial correlations in the noise. Note that deviations from the theoretical spectra arise in the same frequency regimes as the self-spectra. The MAPEs for the reconstructed cross-spectra are \(8.0\%\) and \(537.7\%\) for the real and imaginary components of scenario (A). Similarly, we find MAPEs of \(15.2\%\) and \(361.8\%\) for the real and imaginary components of scenario (C). While the MAPE values for the imaginary component appear large, they are not indicative of substantial reconstruction error. Because $\text{Im}[S_{12}(\omega)]$ is several orders of magnitude smaller than the dominant spectral features, even very small absolute deviations produce large percentage errors. Consequently, the reported MAPE is dominated by division by near-zero values rather than by meaningful discrepancies between the reconstructed and theoretical spectra. Visual inspection and absolute-error comparisons confirm that the reconstructed imaginary components remain in close agreement with the theoretical predictions.

\subsection{Static Noise Parameter Characterization}
Here, we probe the efficacy of the trained graybox model with respect to the static noise parameters. Specifically, we use estimates of expectation values to extract the coherent over-rotation errors in scenario (B) and \(ZZ\)-crosstalk strengths in scenarios (A) and (B). We compare the estimated values to the ground truth $\epsilon_j$ and $J$.

First, we focus on estimation of the strength of \(ZZ\)-crosstalk. We compare signal oscillations in two settings: one in which crosstalk effects are preserved and one in which they are suppressed. In both cases, qubit 1 is initialized in \(\ket{+x}\), FTTPS sequences are applied, and \(\braket{X}\) is measured. In the crosstalk-suppressed setting, qubit 2 is left idle, whereas in the crosstalk-preserving setting, identical sequences are simultaneously applied to both qubits. The ratio of the corresponding signals is given by
\[
\frac{\langle X \rangle_{\text{x-talk preserving}}}{\langle X \rangle_{\text{x-talk suppressing}}} = \cos(2 K J\tau). 
\]
Calculating this ratio of expectation value for the $M/2$ FTTPS and fitting to a cosine, we estimate \(J\) to within \(1.2\%\) of the theoretical value for scenario (A) and \(0.5\%\) for scenario (B).

\begin{figure}[t]
    \centering
    \begin{tabular}{cc} 
        \includegraphics[width=\columnwidth]{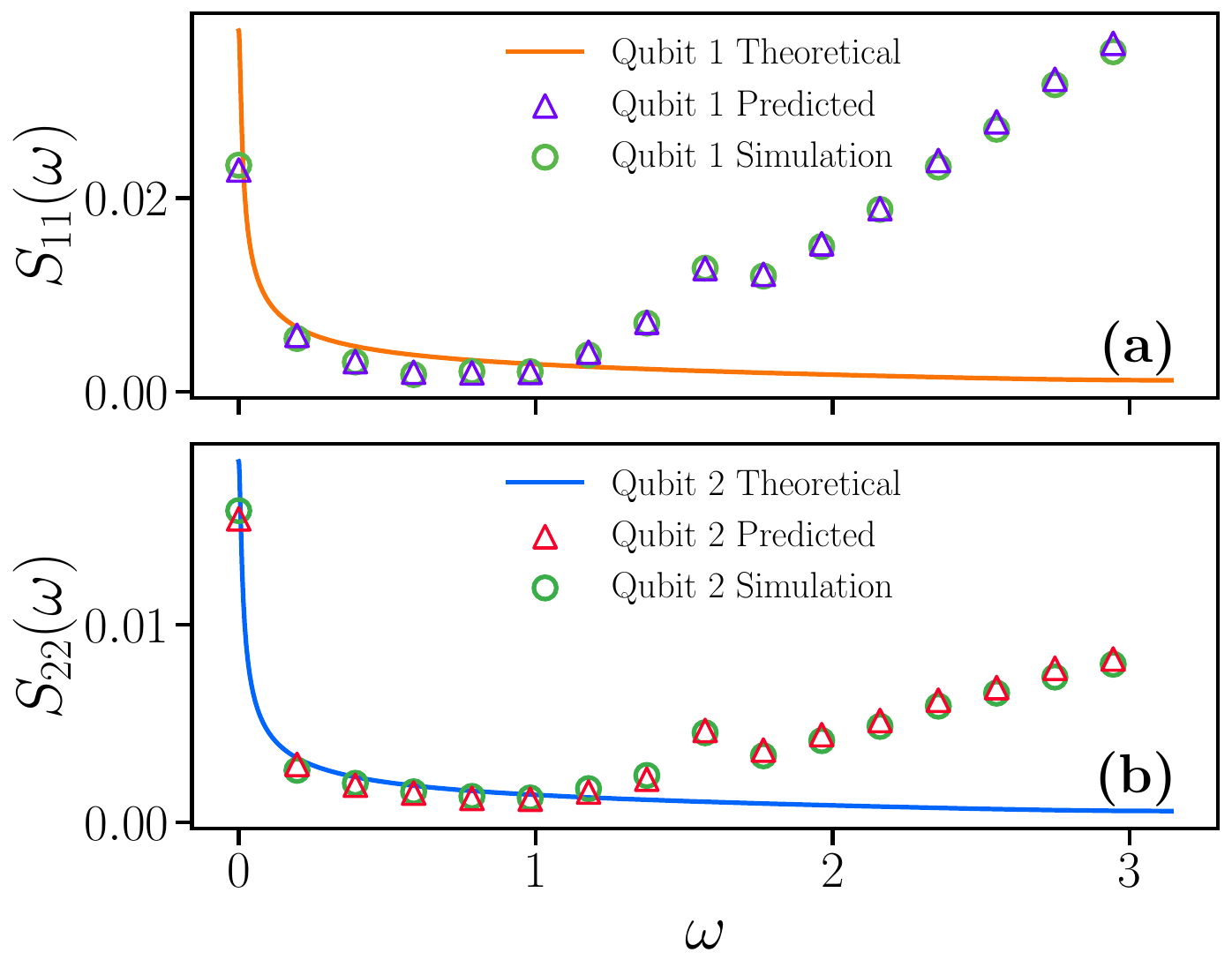}
    \end{tabular}
    \caption{Modified QNS analysis for noise scenario (B), designed to reveal coherent over-rotation errors by changing the preparation and measurement basis. The top and bottom rows correspond to qubits 1 and 2, respectively. Because coherent over-rotation does not appear directly in the standard \(X\)-basis dephasing-oriented protocol, the reconstructed curves differ from the underlying dephasing spectra as expected. The graybox predictions nevertheless agree closely with the directly simulated characterization data.}
    \label{fig:qns-graphs-or}
\end{figure}

Next, we consider the over-rotation error. Because the noise is local, it is sufficient to extract the individual dephasing noise PSDs for each qubit by preparing said qubit in $\ket{+x}$, applying cosine FTTPS, and estimating $\braket{X}$, all while the other qubit remains idle in $\ket{+z}$. This procedure is utilized in the reconstructions shown in Fig.~\ref{fig:qns-graphs-individual}(c)-(d). Note that the presence of over-rotation errors does not affect the estimate of the PSD since the pulse errors commute with the initial state and observable. In contrast, if the initial state and expectation value are modified to $\ket{+y}$ and $\braket{Y}$, the results are quite distinct; see Fig.~\ref{fig:qns-graphs-or}. The reconstructed self-spectra now possess a spectral feature that becomes increasingly larger with frequency. This feature is not native, nor due to improper model learning, but rather an artifact created by the presence of the pulse errors. The simulated FTTPS evolution corroborates this claim in Fig.~\ref{fig:qns-graphs-or}, where the model and simulated reconstructions convey strong agreement.

The presence of these features is intuitively understood by the structure of the FTTPS. Sequences that probe high frequencies require a greater number of $X$ gates and thus naturally accumulate more error. Mathematically, it can be shown that the accumulation for the $m$th cosine FTTPS follows
\begin{equation}
    \braket{ Y^{(m)}_j } = e^{-\chi^{(m)}_j(T)} \cos\left(\pi L_m \epsilon_j/2\right),
\end{equation}
where \(\chi^{(m)}_j(T)\) is the decay parameter due to dephasing noise for qubit $j=1,2$ and $L_m$ is the number of $X$ gates in the $m$th sequence. Similarly, one can show that
\begin{equation}
    \langle X^{(m)}_j \rangle = e^{-\chi^{(m)}_j(T)}.
\end{equation}
Here, we utilize the ratio of these expectation values to extract an estimate of the over-rotation errors:
\begin{equation}
    \frac{\braket{ Y^{(m)}_j}}{\braket{ X^{(m)}_j }} = \cos\left(\pi L_m \epsilon_j/2\right)
\end{equation}
Fitting the data resulting from ratios taken from the set of $K/2$ sequences, we estimate $\epsilon_1$ and $\epsilon_2$ to within 1.5\% and 4.1\% of ground truth, respectively.

\section{Graybox-based Optimized DD}
\label{sec:grayboxdd}

Thus far, we have shown that the trained graybox models recover the noise characteristics of the system. Now, we use the models as surrogates for quantum optimal control. In particular, we perform model-based optimization over DD sequences to identify controls that suppress the learned noisy dynamics. The control inputs are discrete sequences consisting of \(I\) and \(X\) gates, which naturally lends them to GA optimization. We analyze the optimized sequences using the filter function formalism (FFF)~\cite{Cywinski2008, Green2013, PazSilvaViola2014} to assess their ability to suppress both spatial and temporal noise contributions.

\begin{table}[t]
\caption{Comparison of the graybox objective value \(\mathcal{L}\) for the idle sequence, the optimized sequence found by the genetic algorithm, and a PDD baseline. Lower values indicate more effective suppression of the learned noise dynamics. Across all three scenarios, the optimized sequence achieves the smallest objective value.}
    \centering
    \begin{tabular}{cccc}
        \hline\hline
        \textbf{Noise Scenario} & \textbf{Idle} & \textbf{Optimal Sequence} & \textbf{PDD} \\
        \hline
        (A) & 2.23 & $3.7\times 10^{-3}$ & 2.11 \\
        (B) & $6.0\times 10^{-1}$ & $2.7\times 10^{-2}$ & 1.84 \\
        (C) & $3.2\times 10^{-2}$ & $7.1\times 10^{-3}$ & $4.0\times 10^{-2}$ \\
        \hline\hline
    \end{tabular}
    \label{tab:GBVOFidelity}
\end{table}

\subsection{Genetic Algorithms for Optimal Control}
GAs are population-based optimization methods inspired by biological evolution, in which candidate solutions are iteratively improved through selection, crossover, and mutation steps~\cite{Holland1975Adaptation}. They are well suited to the present problem because the control inputs are discrete gate sequences and the search space grows exponentially with sequence length, scaling as \(2^K\). In this setting, exhaustive search is intractable even for moderate \(K\), while GAs provide an efficient heuristic strategy for exploring candidate DD sequences that optimize a desired objective function~\cite{quiroz2013gadd, tong2025gadd}.

As discussed in Sec.~\ref{subsubsec:noise-opt-ctrl}, noise suppression corresponds to driving the effective noise operators \(V_O(T)\) toward the identity. Here, we select a state-independent distance metric as the objective function: the Frobenius distance-squared between a predicted noise operator $U$ and a target evolution $V$ defined by
\begin{equation}
\Gamma(U,V) = \mathrm{Tr}\!\left[(U-V)(U-V)^\dagger\right].
\end{equation}
Because the graybox model predicts a distinct effective operator \(V_O(T)\) for each observable \(O\), we optimize the average distance across the tomographically complete observable set used during training:
\begin{equation}
\mathcal{L} = \frac{1}{N_O}\sum_{O\in \mathcal{P}_2/I} \Gamma\!\left(V_O(T), I\right).
\end{equation}
Minimizing \(\mathcal{L}\) therefore favors control sequences for which the learned noise action is collectively driven as close as possible to the identity across the full observable basis~\cite{youssry2020pulsegraybox}.

For each noise scenario, we initialize a population of 200 candidate DD sequences satisfying the constraint \(U_C(T)=I\). The population is then evolved for 100 generations using selection, crossover, and mutation procedures further elaborated upon in Appendix~\ref{app:ga}. At the end of the optimization, we select the sequence with the lowest value of \(\mathcal{L}\) as the optimal sequence. Optimization histories for all three scenarios are provided in Appendix~\ref{app:ga}.

\begin{figure*}[t]
    \centering
    \begin{tabular}{cc} 
        \includegraphics[width=1\textwidth]{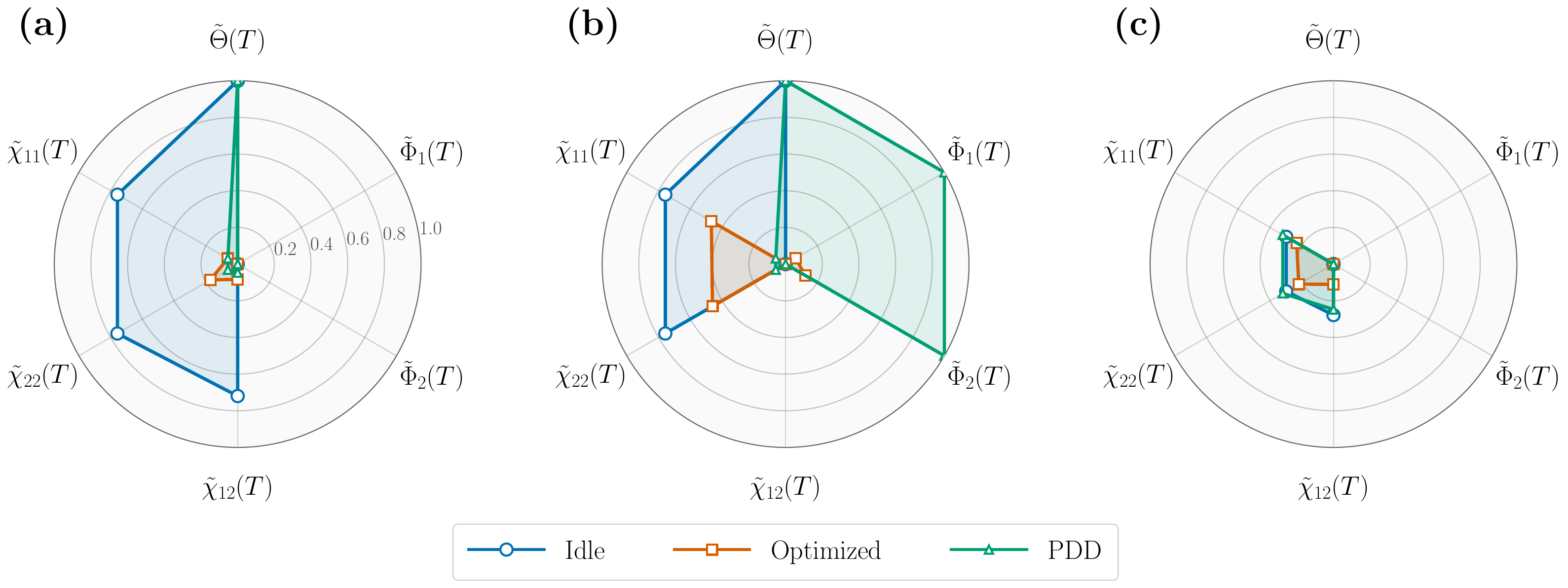}
    \end{tabular}
    \caption{Comparison of the idle sequence, the GA optimized sequence, and a PDD baseline, where panels (a)-(c) denote noise scenarios (A)-(C), respectively. The radar axes quantify the dominant coherent and stochastic noise channels, including \(ZZ\) accumulation \(\tilde{\Theta}(T)\), over-rotation errors \(\tilde{\Phi}_i(T)\), and dephasing overlaps \(\tilde{\chi}_{ij}(T)\). Across all three scenarios, the optimized sequence achieves the most favorable overall profile.}

    \label{fig:GASpider}
\end{figure*}

\subsection{Optimal Sequence Analysis}

The optimal sequences identified by the GA are compared against two baselines: the idle sequence and a Periodic DD (PDD) sequence consisting of evenly spaced \(X\) gates.  Table~\ref{tab:GBVOFidelity} reports the resulting objective values for all three control choices across the three noise scenarios. In each case, the optimized sequence yields the lowest value of \(\mathcal{L}\), indicating that the graybox-guided search identifies controls that offer more effective noise suppression than either idle evolution or a noise-uninformed PDD sequence. However, \(\mathcal{L}\) is computed from the trained graybox model and thus, these comparisons are necessarily model-dependent. We therefore complement the objective function comparison with a filter-function analysis to assess the efficacy of the optimized sequences with respect to the ground truth noise PSDs.

An approach to deriving the FFF is to express $V_O$ in Eq.~\eqref{eq:Vo} as a cumulant expansion~\cite{paz2017multiqubit, zhou2023crosstalkrobust}. Under the assumption of weak noise, i.e., $\|H_N(t)\| \ll \|H_C(t)\|$, where $\|A\|$ denotes the operator norm, the expansion can be truncated to second order. More specifically, for instantaneous pulses and the noise model described by Eq.~\eqref{eq:Hn},
\begin{equation}
    V_O(T) \approx e^{-i C_1(T) -\frac{1}{2} C_2(T)},
    \label{eq:approx-Vo}
\end{equation}
where $C_1(T)$ is proportional to a $ZZ$ error magnitude of
\begin{equation}
    \Theta(T)= J\int^{T}_{0} y_1(t) y_2(t) dt
\end{equation}
and an $i$th qubit over-rotation error accumulation of $\Phi_i(T)=\pi L_i \epsilon_i/2$ for $L_i$ $\pi$-pulses. The switching functions $y_i(t)=\pm 1$ denote modulations whose values switch at the location of an $X$ gate. As such, they are determined from the rotating frame described in Eq.~\eqref{eq:Hn-rot}. The second cumulant $C_2(T)$ is proportional to the overlap integrals
\begin{equation}
    \chi_{ij}(T) = \frac{1}{2\pi}\int^{\infty}_{0} \mathrm{Re}\left[S_{ij}(\omega) \mathcal{G}_{ij}(\omega)\right] d\omega.
\end{equation}
where $\mathcal{G}_{ij}(\omega)=G^*_i(\omega)G_j(\omega)$ denotes the filter functions with $G_i(\omega)=\mathcal{F}[y_i(t)]$ being the Fourier transform of the switching functions. Appendix~\ref{app:qns_prot} contains further details on the expressions described above.

In Fig.~\ref{fig:GASpider}, a comparison between idle, PDD, and the GA optimized sequences is shown with respect to normalized parameters $\tilde{\Theta}(T)$, $\tilde{\Phi}_{i}(T)$, and $\tilde{\chi}_{ij}(T)$. Explicitly, the normalization is determined by $\tilde{\Theta}(T) = \Theta(T)/J$, $\tilde{\Phi}_{i}(T) = \Phi_i(T)/(\pi\epsilon_i K/2)$, and $\tilde{\chi}_{ij}(T) = \chi_{ij}(T)/(\frac{1}{2\pi}\sqrt{\int^{\infty}_{0} \mathrm{Re}\left[S_{ij}(\omega) \right]^2}\sqrt{\int^{\infty}_{0}\mathrm{Re}\left[\mathcal{G}_{ij}(\omega)\right]^2})$, such that zero corresponds to complete suppression, while unity denotes complete preservation. Noise scenarios (A)--(C) are shown in Fig.~\ref{fig:GASpider}(a)--(c), respectively. 

For noise scenario (A), we focus only on $\tilde{\chi}_{11}(T)$, $\tilde{\chi}_{22}(T)$, $\tilde{\chi}_{12}(T)$, and $\tilde{\Theta}(T)$. The optimized sequence reduces all relevant noise contributions relative to idle evolution, in particular, suppressing the \(ZZ\) term more strongly. In contrast to idle evolution, PDD performs well with respect to dephasing-related overlaps \(\chi_{ij}(T)\), but it remains comparatively vulnerable to the static \(ZZ\) interaction. This results from the simultaneous implementation of the PDD sequences on both qubits which preserves crosstalk. The optimized sequence balances suppression of both error types, preserving strong dephasing suppression while nearly eliminating the \(ZZ\) coupling contribution. Thus, the primary gain in scenario (A) is not a uniform reduction on every axis, but a better balance across the competing dephasing and \(ZZ\) channels.

In the case of noise scenario (B), $\tilde{\chi}_{11}(T)$, $\tilde{\chi}_{22}(T)$, $\tilde{\Theta}(T)$, $\tilde{\Phi}_{1}(T)$, and $\tilde{\Phi}_{2}(T)$ are the error types of interest. Similar to scenario (A), the optimized sequence reduces the dephasing and \(ZZ\)-crosstalk contributions relative to idle evolution. Although the optimized sequence is still susceptible to over-rotation errors, it suppresses \(\Phi_1(T)\) and \(\Phi_2(T)\) substantially more than the PDD baseline, which accumulates much larger pulse-induced error. In contrast, the idle sequence avoids over-rotation because no pulses are applied, but it remains maximally exposed to \(ZZ\) coupling and comparatively weak on the dephasing axes. The optimized sequence is therefore the only control that improves all active noise channels simultaneously, rather than trading one dominant error source for another.

We focus on $\tilde{\chi}_{11}(T)$, $\tilde{\chi}_{22}(T)$, $\tilde{\chi}_{12}(T)$ in noise scenario (C). Due to the unique shape of the spectra, the optimized sequence outperforms both the idle and PDD sequences across all dephasing channels. The main performance gain is most apparent near the resonant high-frequency feature, where the optimized control reduces spectral overlap more effectively than the baselines. This indicates that the GA has learned a sequence whose filter function avoids the dominant noise band rather than merely suppressing broadband dephasing uniformly.

Overall, these results show that the graybox-guided GA optimization identifies control sequences that are not only effective in reducing the dominant noise channels, but also adaptively balance coherent and stochastic error suppression in a manner that is consistent with the underlying spectral structure of each noise scenario.

\section{Conclusions}
In this work, we developed and demonstrated a graybox modeling framework for the characterization and control of noisy dynamics in a two-qubit quantum system. By combining physics-based structure with machine learning, the framework provides a data-driven yet physically grounded approach to learning effective noisy dynamics. In particular, the blackbox component, implemented through gated recurrent neural networks, learns control-dependent noise operators, which are then composed with the known control evolution in the whitebox model to recover observable expectation values. This combination of physical structure and flexible function approximation enables the model to capture correlated noise processes without targeted, potentially resource-intensive characterization protocols.

We validated the graybox model through training, validation, and physics-based testing procedures, including quantum noise spectroscopy. The trained model successfully recovered key temporal and static features of the underlying noise, including power spectral densities for spatiotemporally correlated dephasing, \(ZZ\)-coupling strengths, and coherent over-rotation errors due to gate imperfections. We then used the trained graybox model as a surrogate for model-based quantum control, applying a genetic algorithm to identify dynamical decoupling sequences that suppress the learned noisy dynamics. We showed that the optimization discovers control sequences that outperform idle evolution and canonical dynamical decoupling baselines. Through the filter function formalism, we provide further evidence that the optimized sequences balance suppression of both temporally correlated and static noise contributions. Taken together, these findings highlight the potential of graybox modeling to bridge physical insight and machine-learning-based approaches for quantum characterization and control in multi-qubit systems.

Looking forward, this framework can be extended in several important directions. A natural next step is to scale the approach beyond two-qubits to larger multi-qubit settings, where correlated noise and control complexity become even more pronounced. Another promising direction is the integration of multi-qubit graybox models with parametrized pulse-based learning and control, enabling optimization directly at the pulse level rather than through fixed gate-based decompositions. An additional avenue is to extend graybox modeling beyond device-level dynamics to higher layers of the quantum computing stack, where effective noise processes emerge from increasingly abstract computational representations.

\acknowledgements
This work was supported by the U.S. Department of
Energy, Office of Science, Office of Advanced Scientific
Computing Research, Accelerated Research in Quantum
Computing under Award No. DE-SC0025509.

\appendix

\section{Optimized Sequence Generation}
\label{app:data_gen_app}

 As described in Sec.~\ref{data_gen} the graybox models are trained on randomly generated DD sequences, satisfying Eq.~\eqref{eq:dd-cond} for each qubit. This endpoint constraint requires an even number of $X$ gates in each single-qubit control string. The choice of sampling procedure is important because the training set must provide broad coverage over pulse densities while preserving this parity constraint.
A naive approach is to sample each gate independently as either $I$ or $X$. In that case, before enforcing the even-parity constraint, the number of $X$ gates is distributed as
\begin{equation}
K_X \sim \mathrm{Binomial}(K,1/2),
\end{equation}
which is sharply concentrated around $K/2$. As a result, most sampled sequences contain approximately the same number of pulses, while sequences with either few or many $X$ gates are rarely observed. This concentration limits coverage of control regimes, which is relevant for learning the control-dependent noise response.

To broaden the training distribution, we instead sample a Gaussian random variable with mean $K/4$ and standard deviation $\sqrt{K}/1.5$, rounded to the nearest integer, and double the result to obtain an even value of $K_X$. The $K_X$ pulses are then placed uniformly at random within the length-$K$ sequence, with all remaining locations assigned identity gates. This construction automatically enforces Eq.~\eqref{eq:dd-cond} while producing a wider distribution over the number of applied $X$ gates.

\begin{figure}[t]
\centering
\includegraphics[width=\linewidth]{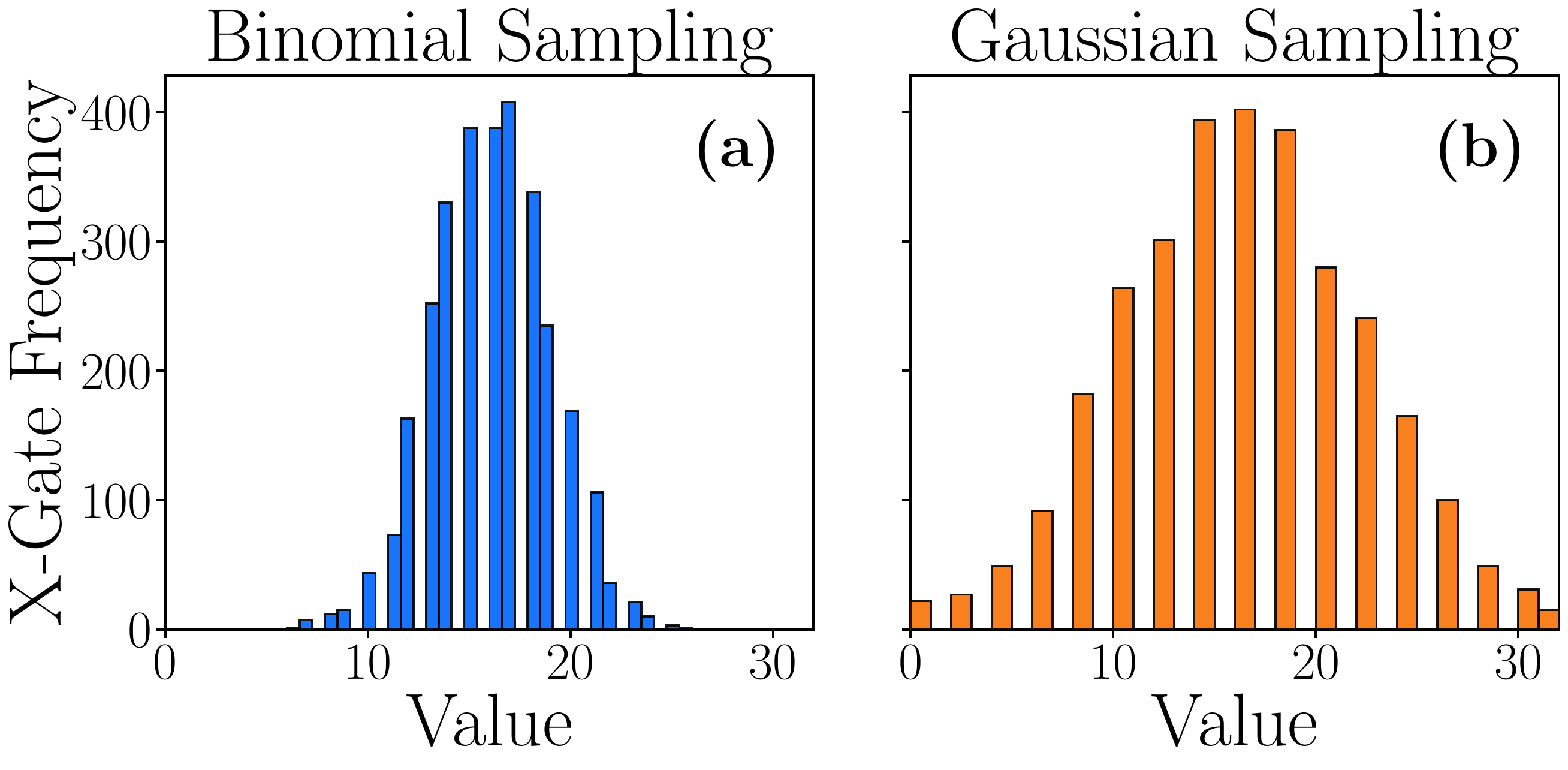}
\caption{Comparison of the number of $X$ gates obtained from binomial and Gaussian sampling for length-$K$ control sequences. Binomial sampling concentrates strongly near $K/2$, whereas the Gaussian sampling procedure used in this work provides broader coverage over pulse densities.}
\label{samplingfig}
\end{figure}

Figure~\ref{samplingfig} illustrates the resulting distributions. The binomial procedure, shown in Figure~\ref{samplingfig}(a), produces a narrow distribution centered near the middle of the sequence-length range. In contrast, the Gaussian procedure, shown in Figure~\ref{samplingfig}(b), samples both low- and high-pulse-density sequences more frequently. This broader sampling improves coverage of the input space seen during training and reduces the extent to which the graybox model is biased toward sequences with approximately $K/2$ pulses.

\section{Graybox Model Training}
\label{app:model_training}
In the implementation used in this study, each input GRU contains 10 hidden units, the entanglement GRU contains 10 hidden units, and each observable-specific GRU contains 60 hidden units. Each observable branch terminates in a dense output layer with 16 nodes, which construct $V_O(T)$ for the whitebox evaluation of the expectation value.

\begin{figure*}[t]
    \centering
    \includegraphics[width=\textwidth]{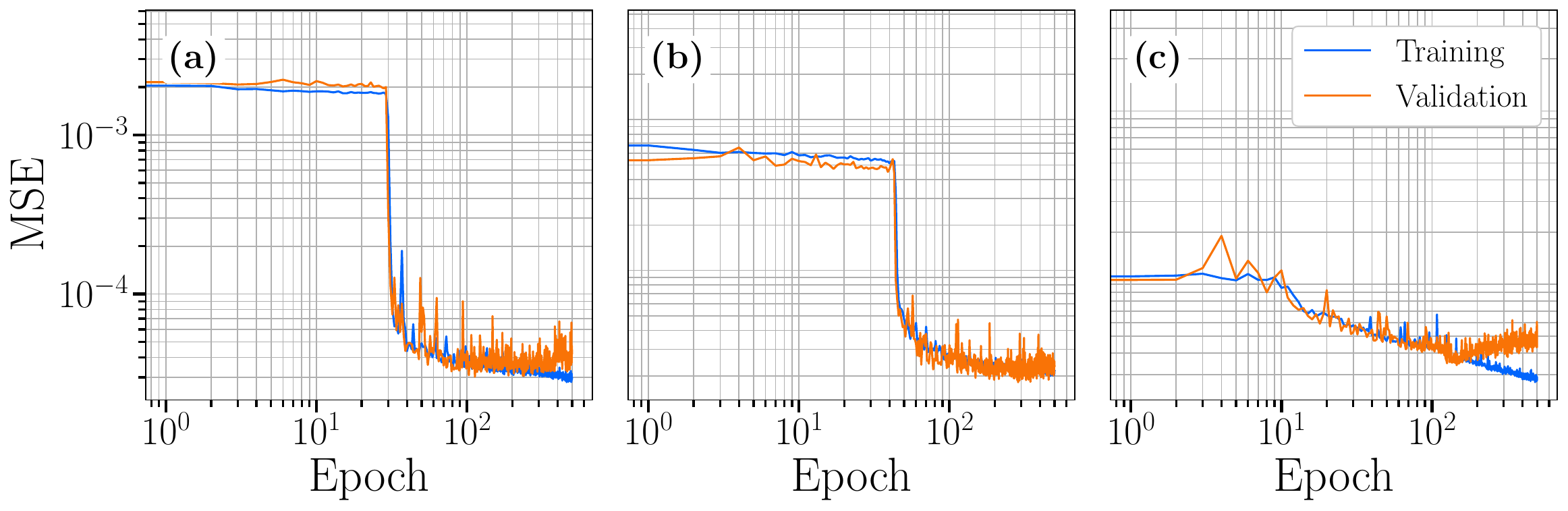}
    \caption{Training and validation mean-squared-error histories for the graybox models trained, where (a)-(c) represent the three noise scenarios (A)-(C). Each model is trained for 500 epochs, and the checkpoint with the lowest validation loss is retained for subsequent characterization and control tasks.}
    \label{fig:mse_grid}
\end{figure*}

A separate graybox model is trained for each noise scenario using the hyperparameters listed in Table~\ref{tab:training_hyperparameters}. The hyperparameters were selected by hand using standard values from related graybox and recurrent-neural-network training studies~\cite{youssry2020pulsegraybox, tensorflow2015whitepaper}. Several hyperparameter choices were explored, but no alternative setting produced a consistent improvement across all three noise scenarios. The learning rate was set to $0.01$, while the number of training epochs and batch size was set to 500 and 250, respectively. During training, $D_{\mathrm{MSE}}$ is recorded for both the training and validation datasets at each epoch. The resulting training histories are shown in Fig.~\ref{fig:mse_grid}. At the end of the training session, the model checkpoint with the lowest validation loss was retained.

\section{Quantum Noise Spectroscopy}
\label{app:qns_prot}

\subsection{Effective Qubit Dynamics}
When investigating the impact of spatiotemporally correlated noise on a quantum system, it is common to leverage the FFF to provide analytical insight. In the case of the expectation values described in Eq.~\eqref{eq:main_graybox_theory}, the FFF can be derived through a cumulant expansion of $V_O(T)$~\cite{paz2017multiqubit}. In the weak noise limit, where the control is strong relative to the noise, the expansion can be truncated to second order such that $V_O(T)$ is approximated as in Eq.~\eqref{eq:approx-Vo}, where $C_1(T)$ and $C_2(T)$ denote the first and second cumulants, respectively. Note that the cumulants are in part determined by the statistical properties of the noise, where the first cumulant is proportional to the mean and the second cumulant is proportional to the variance. For the Hamiltonians described in Eqs.~\eqref{eq:Hc} and \eqref{eq:Hn}, it can be shown that the first cumulant takes the form
\begin{eqnarray}
    C_1(T) &=& \Theta(T) \left(Z_1Z_2 - O^{-1} Z_1 Z_2 O\right) \nonumber\\
    &&+ \sum_i \Phi_i(T) \left(X_i - O^{-1} X_i O\right).
\end{eqnarray}
The first term results from the $ZZ$ crosstalk, while the latter terms arise due to the pulse imperfections. Under the pulse specifications utilized in this study, one can similarly show that the second cumulant is
\begin{equation}
    C_2(T) = \sum_{i,j} \chi_{ij}(T) \mathcal{A}_{ij},
\end{equation}
with $\mathcal{A}_{ij}= 2I - O^{-1} Z_1 O Z_2 - Z_1 O^{-1} Z_2 O$. For further theoretical insight see Refs.~\cite{paz2017multiqubit, zhou2023crosstalkrobust}. Note that the contribution of each cumulant depends upon the observable $O$. As such, certain observables may amplify specific error types, while others may suppress them. QNS exploits this effect by carefully selecting observables and control protocols to isolate errors and characterize them.

\begin{table}[t]
\centering
\caption{Training hyperparameters used for the graybox models.}
\label{tab:training_hyperparameters}
\begin{tabular}{@{}lc@{}}
\hline\hline
\textbf{Hyperparameter} & \textbf{Value} \\
\hline
Optimizer & Adam \\
Learning rate & $0.01$ \\
Batch size & 250 \\
Epochs & $500$ \\
Training sequences & $2500$ \\
Validation sequences & $625$ \\
Checkpoint criterion & Lowest validation MSE \\
\hline\hline
\end{tabular}
\end{table}

\subsection{FTTPS Protocol}
Here we summarize the FTTPS QNS protocol used to reconstruct
the local dephasing spectra \(S_{1,1}(\omega)\), \(S_{2,2}(\omega)\), and
the cross-spectrum \(S_{1,2}(\omega)\). We utilize a protocol originally developed in Ref.~\cite{amezcua2026assessingspatiotemporallycorrelatednoise} that additionally affords characterization of stochastic \(Z_1Z_2\) noise spectra. In the present work, however, this protocol is used solely for constructing the PSDs for the dephasing processes \(\beta_1(t)\)
and \(\beta_2(t)\), while the deterministic \(ZZ\) contribution is characterized
separately.

Let \(T\) denote the total sequence duration and let \(W\) denote the
number of frequency bins used in the reconstruction. In our implementation,
\(W=K/2\), where \(K\) is the number of gates in the FTTPS sequence. The
center frequency associated with FTTPS order \(m\) is
\begin{equation}
    \omega_m = \frac{2\pi m}{T},
    \qquad m=0,\ldots,W-1 .
\end{equation}
We denote by \(C_j^{(m)}\), \(S_j^{(m)}\), and \(F_j\) the cosine FTTPS, sine FTTPS, and free evolution, respectively, of order \(m\) applied to
qubit \(j\). 

The subset of the FTTPS protocol used in this work is as follows.

\begin{enumerate}[label=(\roman*)]
    \item 
    Prepare the qubits in $\ket{+x}\ket{+z}$.
    Apply \(C_1^{(m)}\) to qubit 1 and \(F_2\) to qubit 2. Measure
    $\braket{ X_1}$.

    \item
    Prepare the qubits in $\ket{+z}\ket{+x}$.
    Apply \(F_1\) to qubit 1 and \(C_2^{(m)}\) to qubit 2. Measure
    $\braket{ X_2}$.

    \item 
    Prepare the qubits in $\ket{+x}\ket{+x}$.
    Apply \(C_1^{(m)}\) to qubit 1 and \(C_2^{(m)}\) to qubit 2. Measure
    $\braket{ X_1 X_2}$ and $\braket{ Y_1 Y_2}$.

    \item 
    Prepare the qubits in $\ket{+x}\ket{+x}$.
    Apply \(C_1^{(m)}\) to qubit 1 and \(S_2^{(m)}\) to qubit 2. Measure
    $\braket{ X_1 X_2}$ and $\braket{ Y_1 Y_2}$.

\end{enumerate}

For the single-qubit spectra, the measured expectation values are converted
to decay rates according to
\begin{align}
    \chi_{1,1}^{CF_m}(T)
    &=
    -\ln\!\left(
    \braket{ X_1}_{+x+z}^{CF_m}
    \right),
    \label{eq:qns_chi_11_app}\\
    \chi_{2,2}^{FC_m}(T)
    &=
    -\ln\!\left(
    \braket{ X_2}_{+z+x}^{FC_m}
    \right),
    \label{eq:qns_chi_22_app}
\end{align}
where the superscripts correspond to the control protocols and the subscripts denote the initial states for the two qubits. These quantities isolate the dephasing contributions from
\(S_{1,1}(\omega)\) and \(S_{2,2}(\omega)\), respectively.

For the cross-spectrum reconstruction, we first define
\begin{align}
    \Gamma^{CC_m}
    &=
    \langle X_1X_2\rangle_{+x+x}^{CC_m}
    +
    \langle Y_1Y_2\rangle_{+x+x}^{CC_m},
    \label{eq:qns_gamma_cc_app}\\
    \Gamma^{CS_m}
    &=
    \langle X_1X_2\rangle_{+x+x}^{CS_m}
    +
    \langle Y_1Y_2\rangle_{+x+x}^{CS_m}.
    \label{eq:qns_gamma_cs_app}
\end{align}
The corresponding decay rates are
\begin{align}
    \chi_{1,2}^{CC_m}(T)
    &=
    \ln\!\left( \Gamma^{CC_m} \right),
    \label{eq:qns_chi_cross_cc_app}\\
    \chi_{1,2}^{CS_m}(T)
    &=
    \ln\!\left( \Gamma^{CS_m} \right)
    \label{eq:qns_chi_cross_cs_app}
\end{align}
The \(CC_m\) sequence class is used to reconstruct
\(\mathrm{Re}[S_{1,2}(\omega)]\), while the \(CS_m\) sequence class is used
to reconstruct \(\mathrm{Im}[S_{1,2}(\omega)]\). In all cases, the noise PSDs are determined by discretizing the integrals $\chi_{ij}(T)$ and solving for the PSDs as a linear system of equations. Further details on this protocol can be found in Ref.~\cite{amezcua2026assessingspatiotemporallycorrelatednoise}.

\begin{table}[b]
\centering
\caption{GA parameters.}
\label{tab:ga_params_appendix}
\begin{tabular}{@{}lc@{}}
\hline\hline
\textbf{Parameter} & \textbf{Value} \\
\hline
Initial population size & $200$ \\
Surviving sequences per generation & $100$ \\
Crossover probability & $0.7$ \\
Mutation probability & $0.2$ \\
Generations & $100$ \\
\hline\hline
\end{tabular}
\end{table}

\begin{figure*}[t]
\centering
\includegraphics[width=\textwidth]{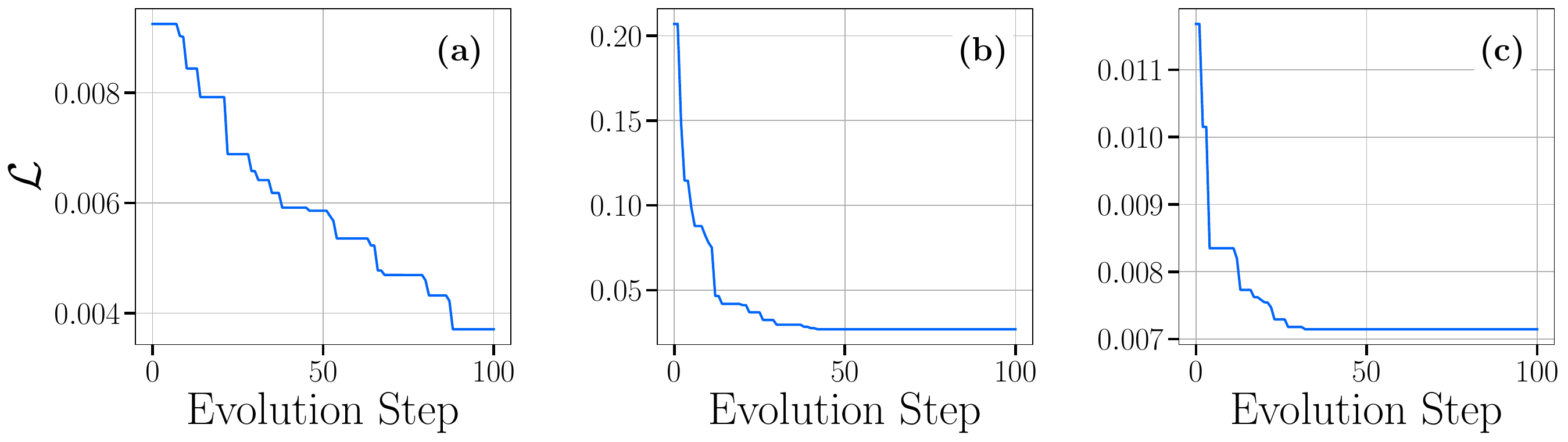}
\caption{GA optimization histories for noise scenarios (A)--(C). Each scenario is optimized for 100 generations, and the candidate sequence with the smallest $\mathcal{L}$ is chosen as the best sequence.}
\label{fig:ga_histories_appendix}
\end{figure*}

\section{Genetic Algorithm Implementation}
\label{app:ga}

Here, we provide additional details on the GA used to construct noise-tailored DD sequences. The optimization parameters used in this study are listed in Table~\ref{tab:ga_params_appendix}.

\subsection{Population Initialization}

The GA is initialized with a population of 200 candidate DD sequences. Each candidate consists of a pair of binary control strings, one for each qubit. A value of $0$ denotes an identity gate, while a value of $1$ denotes an $X$ gate.

Each candidate sequence is constrained to satisfy Eq.~\eqref{eq:dd-cond}
for each qubit $j$. This endpoint constraint is enforced by requiring an even number of $X$ gates on each qubit. The initial population is generated by randomly sampling sequences that satisfy this parity constraint.

\subsection{Selection}
At each generation, the objective value $\mathcal{L}$ is evaluated for every candidate sequence using the trained graybox model. Candidate sequences are ranked according to their objective values after crossover and mutation, and the $100$ best-performing sequences are retained as parents for the next generation.

\subsection{Crossover}

New candidate sequences are generated from the surviving parent sequences using single-point crossover. During each crossover event, two parent sequences are selected. For each qubit control string, a crossover point is sampled independently and uniformly along the sequence length. The entries after the selected crossover point are then exchanged between the two parents for that qubit, producing two offspring sequences. Crossover is applied with probability $p_{\mathrm{cross}} = 0.7$.

Because the crossover point is sampled independently for each qubit, the crossover operation can exchange different portions of the two single-qubit control strings. After crossover, the resulting offspring are checked to ensure that they satisfy the endpoint DD constraint for both qubits. If the constraint is violated, the repair procedure described below is applied before the offspring are evaluated.

\subsection{Mutation}

Mutation is applied to introduce additional diversity into the population. During mutation, a position in a given offspring control string is selected uniformly at random and flipped from $0$ to $1$ or from $1$ to $0$. Mutation is applied with probability $p_{\mathrm{mut}} = 0.2.$ Because mutation can violate the even-parity constraint on the number of $X$ gates, a repair step is applied after mutation when necessary. We elaborate on this process below.

\subsection{Constraint Repair}

After crossover and mutation, each candidate sequence is checked for consistency with the DD endpoint constraint. If a single-qubit control string contains an odd number of $X$ gates, then one additional entry in that control string is selected uniformly at random and flipped. This restores even parity while making the smallest possible change to the candidate sequence. This procedure ensures that every sequence evaluated by the graybox objective satisfies the required DD constraint.



\subsection{Pseudocode}

The genetic algorithm proceeds as follows:
\begin{enumerate}
    \item Initialize a population of $200$ candidate sequences satisfying Eq.~\eqref{eq:dd-cond}.
    \item Evaluate the objective value $\mathcal{L}$ for each candidate using the trained graybox model.
    \item Rank candidates by objective value.
    \item Select the $100$ best-performing candidates as parents for the following generation.
    \item Generate offspring through single-point crossover with probability $p_{\mathrm{cross}}$, sampling the crossover point independently for each qubit control string.
    \item Apply mutation to offspring with probability $p_{\mathrm{mut}}$.
    \item Repair any offspring that violate the endpoint constraint.
    \item Seed next generation with the $100$ best-performing candidates out of the resulting population of parents and offspring.
    \item Repeat steps $5$--$8$ for $100$ generations.
    \item Return the candidate sequence with the lowest objective value.
\end{enumerate}

\subsection{Optimization Histories}

For each noise scenario, the best and average objective values are recorded at each generation. These optimization histories are shown in Fig.~\ref{fig:ga_histories_appendix}. The histories provide a diagnostic of GA convergence and show how rapidly the population discovers lower-cost DD sequences. For all the scenarios, we see substantial improvement relative to the initial population.

\bibliographystyle{apsrev4-2}
\bibliography{paper_refs}

\end{document}